\PassOptionsToPackage{hyphens}{url}
\documentclass[submission,copyright,creativecommons]{eptcs}
\hypersetup{breaklinks=true}

\providecommand{\event}{ACL2-2026}

\usepackage[all]{hypcap}
\usepackage{alltt}
\usepackage{amssymb}
\usepackage{enumitem}
\usepackage[T1]{fontenc}

\usepackage{tikz}
\usetikzlibrary{arrows.meta,positioning,fit,calc}
\usepackage{underscore}
\usepackage{xcolor}

\newcommand{\secref}[1]{Section \ref{#1}}
\newcommand{\figref}[1]{Figure \ref{#1}}

\newcommand{\code}[1]{\texttt{#1}} 
\definecolor{commentgray}{gray}{0.4}
\newcommand{\ccode}[1]{\texttt{\textcolor{commentgray}{#1}}} 
\newenvironment{bcode} 
 {\begin{quote}\small\begin{alltt}}
 {\end{alltt}\end{quote}}

\newcommand{\aeneas}{Aeneas}
\newcommand{\charon}{Charon}
\newcommand{\rustc}{\code{rustc}}
\newcommand{\mir}{MIR}

\begin{document}

\title{Verifying RustCrypto's Fixsliced AES-128 in ACL2: \\
       An Aeneas Backend and an Executable MIR
       Semantics\thanks{Substantial parts of this paper, and much of the
       work it describes --- the Aeneas ACL2 backend, the AES-128 proof
       development, and the MIR interpreter and loader --- were produced
       by Claude Fable 5, an AI assistant from Anthropic, working under
       the author's direction; see \secref{sec:introduction}.}}

\author{Eric McCarthy
        \institute{Kestrel Institute \quad \url{https://kestrel.edu}}}

\def\titlerunning{Verifying Rust's AES-128 in ACL2}
\def\authorrunning{E. McCarthy}

\maketitle

\begin{abstract}
Aeneas translates safe Rust programs into pure functional code by
symbolically resolving borrows, with existing backends for F\(^*\), Rocq,
HOL4, and Lean.  We present an ACL2 backend for Aeneas, together with
supporting changes to Aeneas and to its Rust front end Charon, and use it
to verify a real-world cryptographic implementation: the RustCrypto
project's 32-bit fixsliced AES-128, extracted essentially verbatim from
the upstream crate.  We prove that the extracted encryption and
decryption functions, key schedule included, equal the existing ACL2
AES-128 specification for all keys and blocks, with every bounds check
and assertion proven to pass.  The proofs combine GL bit-blasting for
bit-level facts about the bitsliced S-box and state packing with
structured rewriting for the round ladders' mask and frame algebra, over
fueled recursive models of the upstream loops.  To reduce the trust
placed in the unverified Rust-to-ACL2 translation chain, we also present
an executable MIR semantics in ACL2 covering every operation the crate
uses, with a loader for the compiled crate's MIR: the interpreter runs
the same AES inside ACL2, reproduces the FIPS-197 vectors, and agrees
with the same AES-128 specification on differential tests, independently
of the Aeneas translation --- a step toward translation validation of the
extraction.
\end{abstract}

\section{Introduction}
\label{sec:introduction}

Rust has become a language of choice for security-critical
infrastructure: its ownership type system rules out memory errors in
safe code by construction.  Memory safety, however, is not functional
correctness, and the verification of Rust programs has become an active
industrial concern---the Rust standard library now runs a verification
campaign of over 16{,}000 proof harnesses per code change in continuous
integration~\cite{kani}.  Nearly all of this tooling either verifies
Rust in place, with specifications embedded in the source, or extracts
it to other proof assistants (\secref{sec:related}).  ACL2~\cite{acl2-book}, with its
executable specifications, industrial-strength rewriting, and an
existing library of cryptographic specifications---including an AES-128
specification already used to verify JVM bytecode and x86
implementations~\cite{axe,axe-jvm}---has met Rust only for programs
written to fit a restricted subset designed for
transpilation~\cite{hardin-rar,hardin-dlx}; it has had no general
path from the ecosystem's existing code.

This paper builds that path and walks it end to end, making three
contributions.  First, an \textbf{ACL2 backend for
Aeneas}~\cite{aeneas}, the borrow-resolving translator from safe Rust
to pure functional code, together with supporting changes to Aeneas and
its front end \charon~\cite{charon-paper}: extraction to an untyped,
first-order target, with a monomorphization carve-out, defunctionalized
iterators, and fueled loop models (\secref{sec:backend}).  Second, a
\textbf{verified real-world cipher}: the RustCrypto project's 32-bit
fixsliced AES-128, vendored essentially verbatim from the upstream
crate under a mechanical audit (\secref{sec:casestudy}), with both
extracted directions---encryption and decryption, key schedule
included---proved equal to the ACL2 AES-128 specification for all keys
and blocks, every assertion and bounds check proved to pass
(\secref{sec:proofs}); our emphasis throughout is the ACL2
path---the audit discipline, the proof architecture, and the proof's
place in the family of verifications against this same specification,
after JVM bytecode and x86.
Third, an \textbf{executable MIR semantics} in ACL2 with a loader for
the compiled crate's MIR, giving the same program an independent second
reading that reproduces the FIPS-197 vectors and agrees with the same
specification on differential tests (\secref{sec:interpreter}).

The three artifacts compose into an assurance case
(\figref{fig:pipeline}): one path proves the extracted program correct;
the other path checks the compiled program independently of \aeneas{}
and our backend, sharing only \rustc{} and \charon's translation of
\mir{}, run with different options; and the remaining trusted
components are explicit, each with a concrete plan to discharge it
(\secref{sec:future}).  Throughout, we emphasize reusable method over
one-off proof: the mechanical vendoring audit, the division of labor
between GL bit-blasting and structured rewriting, and the
probe-then-prove discovery loop are all portable to the next crate and
the next algorithm.

In accordance with the workshop's guidance on the use of AI assistants:
the Aeneas backend, the proof development, and the MIR semantics and
loader described in this paper were developed by Claude Fable 5, an AI
assistant from Anthropic, working under the author's direction; the
author specified goals, reviewed the work, and certified and integrated
all results.  This paper was drafted the same way.  The supporting
materials---all books, certifiable from scratch---accompany the
submission (\secref{sec:conclusion}).

\section{Background}
\label{sec:background}


\subsection{Rust, borrows, and purity}
\label{sec:background-rust}

Rust manages memory without garbage collection through
\emph{ownership}: every value has one owner, other code sees it only
through borrows---shared references (\code{\&T}, read-only, many at
once) or mutable references (\code{\&mut T}, exclusive)---and the
compiler's borrow checker enforces the discipline statically.  The
payoff for verification is that safe Rust, despite its imperative
surface, is observationally close to a functional language: exclusive
mutation with no aliasing means a mutable update can be read as
producing a new value.  That reading is exactly what
Aeneas~\cite{aeneas} makes precise, resolving borrows symbolically and
emitting pure functions---mutation becomes value threading, and a
mutable borrow passed into a call comes back as an ordinary result.

\subsection{The pipeline: \rustc, \mir, \charon, Aeneas}
\label{sec:background-pipeline}

\rustc{} lowers source through several intermediate representations to
\mir, the mid-level intermediate representation on which borrow
checking and optimization run: a small control-flow-graph language of
statements, terminators, and places, with monomorphized types
(generics specialized away) available.  \charon~\cite{charon-paper} extracts \mir{} from the
compiler and serializes it (as ULLBC, and structured into LLBC) for
external analyzers; Aeneas consumes LLBC, performs its borrow-resolving
symbolic execution, and hands each backend a pure AST.  Prior backends
target F\(^*\), Rocq, HOL4, and Lean; \secref{sec:backend} describes
ours.  Because Aeneas does not establish termination, recursive
functions are extracted with fuel.

\subsection{The ACL2 AES-128 specification}
\label{sec:background-spec}

The verification target is the AES-128 specification in the ACL2
community
books (\code{kestrel/\allowbreak crypto/\allowbreak aes}): an executable, audited
rendering of FIPS-197~\cite{fips197}, covering both cipher directions and the key
expansion.  It is not new, and that is the point---the same
specification has anchored Axe-based verifications of JVM bytecode and
x86 implementations of AES~\cite{axe,axe-jvm}, so a proof against it places
extracted Rust in an existing family of verified implementations
(\secref{sec:related}).

\begin{figure}[t]
\centering
\begin{tikzpicture}[
  font=\scriptsize,
  box/.style={draw, rounded corners=1pt, fill=gray!10, align=center,
              inner sep=3pt, minimum height=6.5mm},
  spec/.style={draw, thick, align=center, inner sep=4pt},
  tr/.style={->, >=Stealth, gray!60!black},
  trl/.style={font=\tiny\itshape, text=gray!30!black},
  node distance=5mm and 9mm]
  \node[box] (src) {Rust source\\(\code{aes} crate)};
  \node[box, right=of src] (mir) {\mir};
  \node[box, right=of mir, minimum width=18mm] (llbc) {LLBC};
  \node[box, below=5mm of llbc] (ullbc) {ULLBC};
  \node[box, right=of llbc] (ast) {pure\\functions};
  \node[box, right=of ast] (acl2) {extracted\\ACL2 book};
  \node[box, below=21mm of mir] (prog) {\mir{} program\\(ACL2 fixtypes)};
  \node[spec] (specn) at (acl2.south |- prog) {ACL2 AES-128 spec\\(\code{kestrel/crypto/aes})};
  \draw[tr] (src) -- node[trl, above] {\upshape\rustc} (mir);
  \draw[tr] (mir) -- node[trl, above] {\charon} (llbc);
  \draw[tr] (mir.south) |- node[trl, below, pos=0.75] {\charon} (ullbc.west);
  \draw[tr] (llbc) -- node[trl, above] {\aeneas} (ast);
  \draw[tr] (ast) -- node[trl, above] {backend} (acl2);
  \draw[tr] (ullbc.south) -- node[trl, right, pos=0.45] {ACL2 loader} (prog.north east);
  \draw[<->, >=Stealth, double, thick]
    (acl2.south) -- node[left, align=right, font=\scriptsize, xshift=-1mm]
    {\textbf{proved:}\\\code{encrypt-correct}\\\code{decrypt-correct}} (specn.north);
  \draw[<->, >=Stealth, dashed]
    (prog) -- node[trl, font=\fontsize{6.6}{8}\selectfont\itshape, above]
                {ACL2 \mir{} interpreter}
              node[below=0.5mm, pos=0.5, font=\scriptsize, align=center]
    {tested: FIPS-197,\\differential vectors} (specn);
\end{tikzpicture}
\caption{Two paths from the Rust source to the ACL2 AES-128
  specification.  Gray arrows are trusted (unverified) translations; the
  doubled arrow is the machine-checked equivalence for all keys and
  blocks; the dashed arrow is differential testing, which runs the
  \mir{} program on the ACL2 \mir{} interpreter (also trusted).  The two
  paths share
  \rustc{} and \charon's translation of \mir{}, run with different
  options: for the first path, \charon{} translates promoted \mir{} into
  monomorphized, structured LLBC; for the second, runtime \mir{} into
  unmonomorphized ULLBC.  Neither \aeneas{} nor the backend is on the
  second path.}
\label{fig:pipeline}
\end{figure}
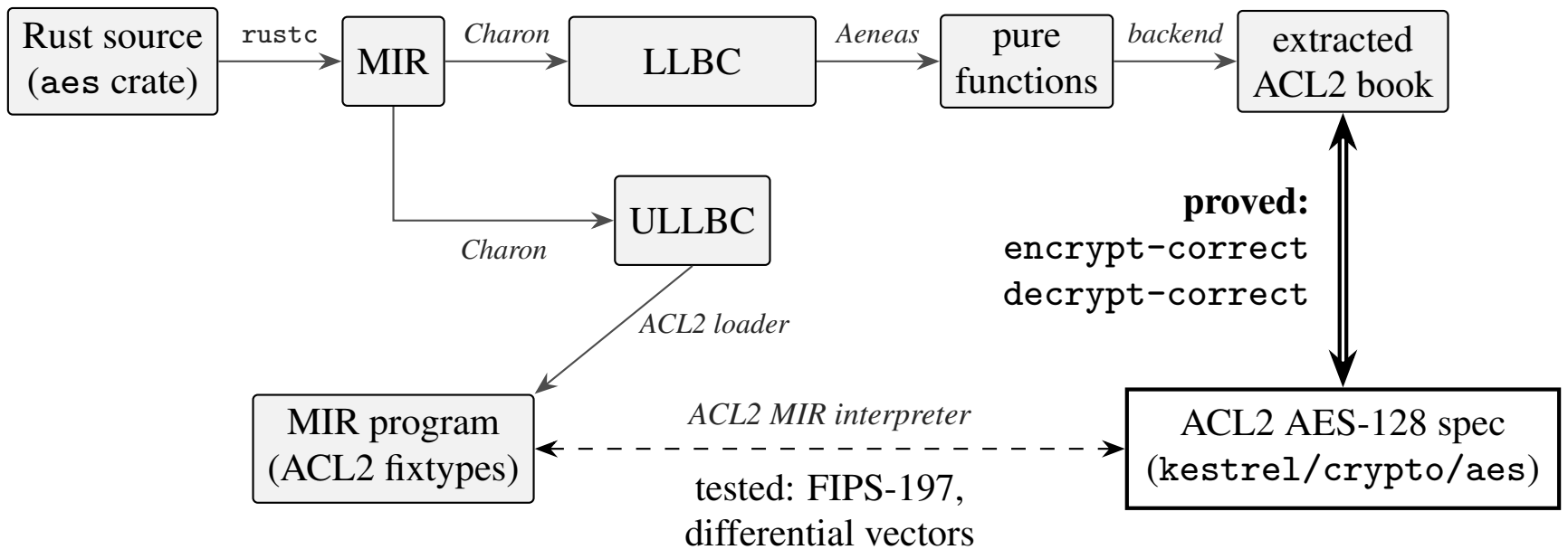

\section{An ACL2 Backend for Aeneas}
\label{sec:backend}

Aeneas~\cite{aeneas} ends its borrow-resolving translation with a pure
abstract syntax tree: functions and algebraic data types with no references, no
lifetimes, and no mutation, in which the effects Rust expresses through
panics---failed bounds checks, failed assertions, integer
overflow---appear as explicit error results.  Our backend prints this
AST as ACL2.  Each crate becomes one generated book; each Rust function
becomes a \code{defun} written in a monadic \code{b*} style over a
\code{result} sum with \code{ok} and failure constructors, so that a
Rust function of type \code{fn(...) -> T} whose execution can panic
becomes an ACL2 function returning either \code{(ok v)} or a failure
value that all callers propagate.  For example, the one-line upstream
rotation helper

\begin{bcode}
fn rotate_rows_1(x: u32) -> u32 \{ ror(x, ror_distance(1, 0)) \}
\end{bcode}

\noindent
extracts as

\begin{bcode}
(defun aes-fixslice-encrypt-rotate-rows-1 (x)
  (b* (((ok v3) (aes-fixslice-encrypt-ror-distance 1 0)))
  (aes-fixslice-encrypt-ror x v3)))
\end{bcode}

\noindent
with names systematically derived from the crate and function path.

\subsection{The Rust primitives model}
\label{sec:backend-primitives}

Generated books include a handwritten book, \code{rust-primitives},
that gives first-order ACL2 meanings to the Rust value layer the
extracted code manipulates: machine integers of each width with checked
arithmetic (\code{u32-add} returns \code{ok} on in-range sums and a
failure otherwise, with rules characterizing both cases), total
bitwise operations, monadic shifts (a shift amount at or beyond the
width is an arithmetic overflow, a panic under the overflow checks in
force here), rotations, and truncating and widening casts.  Arrays
and slices are lists with bounds-checked monadic \code{array-index} and
\code{array-update}; range values are structures; and the
\code{Result}/\code{Option} plumbing of the standard library
completes the layer.
Upstream \code{debug\_assert!}s extract as \code{massert} forms---
\code{ok}-binders on the asserted condition---so a verified theorem
about an extracted function establishes that every assertion and bounds
check along the way succeeds (\secref{sec:proofs}).

\subsection{Loops and fuel}
\label{sec:backend-fuel}

Aeneas does not prove termination, so recursive functions---including
the recursive loop functions produced from upstream
\code{loop \{ ... break \}} text---take an explicit fuel argument and
return a distinguished out-of-fuel failure when it is exhausted.  A
driver passes its fuel to each loop it calls, and each recursive call
decrements it (both visible in the example of
\secref{sec:backend-iterators}).  Our
correctness theorems instantiate a concrete fuel that the proofs show
sufficient: the theorems conclude an \code{ok} result, so fuel
exhaustion is ruled out along with every other failure.  The AES crate
exercises this on its three upstream loop shapes: the key schedule's
\code{rcon} fold, the encrypt round loop, and the decrypt round loop
with its descending offset counter and mid-body \code{break}.

\subsection{Iterators, defunctionalized}
\label{sec:backend-iterators}

The hardest constructs to extract are the slice iterations: upstream
\code{shift\_rows\_*} and \code{add\_round\_key} are \code{for} loops
over \code{iter()}, \code{iter\_mut()}, and \code{zip}.  For mutable
iteration, Aeneas threads \emph{backward functions}: the translated
loop state includes a continuation that writes the mutated elements
back into the slice, so one argument of the loop function is itself a
function, and the result is not directly first-order.  The printer
removes the higher-order structure in two steps.  First, it gives the
opaque iterator types concrete first-order models: \code{Iter} and
\code{IterMut} become the underlying list paired with a cursor
position, \code{Zip} becomes a pair of iterators, and the constructor
and \code{next} operations are generated to match.  Second, it
\emph{defunctionalizes} the write-back continuation into a list of
pending writes: the identity continuation becomes \code{nil}, each
wrapping lambda becomes a \code{cons}, and generated companion
functions apply the list.  After $k$ calls to \code{next} the cursor
sits at position $k$, and applying the pending writes newest-first
puts each value back in the slot its \code{next} read.  A dedicated
probe crate in the test suite checks this translation and its proof
treatment independently of AES.

The crate's simplest instance shows both steps at full size.  Upstream:

\begin{bcode}
fn shift_rows_2(state: &mut [u32]) \{
    debug_assert_eq!(state.len(), 8);
    for x in state.iter_mut() \{
        delta_swap_1(x, 4, 0x0f000f00);
    \}
\}
\end{bcode}

\noindent
extracts as a recursive loop function and its caller---shown lightly
reformatted, with \code{declare} forms elided and the generated
standard-library names shortened:

\begin{bcode}
(defun aes-fixslice-encrypt-shift-rows-2-loop0 (n iter back)
  \ccode{;; n: fuel.  iter: the IterMut model, list plus cursor.}
  \ccode{;; back: the pending writes---the loop's defunctionalized}
  \ccode{;; write-back continuation.}
  (if (zp n) (result-fail (err-out-of-fuel))
  (b* ((n_181 (1- n))             \ccode{; fuel decrements on each call}
       ((ok v182_182) (IterMut-next iter))
       (v183_183 (car v182_182))  \ccode{; an Option: Some(x) or None}
       (iter_184 (cdr v182_182))) \ccode{; iterator, cursor advanced}
  (option-case v183_183
    \ccode{;; None: iterator exhausted---replay the pending writes,}
    \ccode{;; newest first, each into the slot its next read}
    :none (ok (apply-back back iter_184))
    \ccode{;; Some(x): the loop body, then push one pending write;}
    \ccode{;; this cons is "each wrapping lambda becomes a cons"}
    :some (b* ((x_188 (option-some->f0 v183_183))
               ((ok x_189) (aes-fixslice-encrypt-delta-swap-1
                            x_188 4 251662080)))
          (aes-fixslice-encrypt-shift-rows-2-loop0
           n_181 iter_184 (cons x_189 back)))))))

(defun aes-fixslice-encrypt-shift-rows-2 (n state-var)
  (b* (((ok left-val_192) (vec-len state-var))
       ((ok &) (massert (equal left-val_192 8))) \ccode{; debug_assert!}
       (iter_195 (IterMut state-var 0))    \ccode{; cursor at position 0}
       ((ok back_198)
        (aes-fixslice-encrypt-shift-rows-2-loop0 n iter_195 nil)))
                                  \ccode{; nil: identity continuation}
  (ok (IterMut->lst back_198))))  \ccode{; the updated slice}
\end{bcode}

\noindent
Everything \secref{sec:backend-fuel} and this subsection describe is on
the surface: the fuel \code{n}, threaded and decremented; the iterators
as data; and \code{back} growing one \code{cons} per element, replayed
when \code{next} returns \code{None}.

\subsection{Supporting changes to Charon and Aeneas}
\label{sec:backend-charon}

ACL2's first-order world wants monomorphic code.
\emph{Monomorphization} is the compile-time step that replaces each
generic definition with specialized copies, one for each concrete type
it is used at, until no type parameters remain; it is how \rustc{}
ordinarily reaches machine code, and \charon~\cite{charon-paper} can
perform it in the pipeline.  But done indiscriminately it bakes out
instantiations that carry borrows (such as \code{Option<\&mut u32>}
and the slice iterator types), erasing region information that
Aeneas's analysis needs and causing it to reject the input.  We therefore run a
carve-out configuration, contributed to our \charon{} fork: types
capable of carrying mutable borrows stay polymorphic while everything
else monomorphizes, with associated types lifted and ADT clauses
removed so the result still prints first-order.  The AES crate
needs this on exactly the iterator shapes above; the configuration
is general, and we plan to contribute it upstream.  Monomorphization
is a choice, not forced: ACL2 being untyped, generic code could
instead be printed with first-order dictionary passing.  Monomorphic
code is what the proofs want anyway---the GL bit-blasts of
\secref{sec:proofs-gl} run on concrete widths---and it keeps the
generated book executable and recognizable against its source.

\section{Case Study: RustCrypto's Fixsliced AES-128}
\label{sec:casestudy}

\subsection{Fixslicing}
\label{sec:casestudy-fixslicing}

The RustCrypto \code{aes} crate's~\cite{rustcrypto-aes} portable software fallback is a
\emph{fixsliced} implementation, a constant-time bitsliced
representation due to Adomnicai and Peyrin~\cite{fixslicing}.  The 32-bit variant
processes two blocks per call: the 256 bits of two AES states are
transposed into eight 32-bit words, one per bit position, so that the
S-box becomes a fixed Boolean circuit over the words and the whole
cipher runs without data-dependent memory access.  Classical
bitslicing must still permute the representation for ShiftRows every
round; fixslicing instead \emph{fixes} the slice layout and rotates the
round operations around it.  The per-round standalone ShiftRows
disappears: the state simply drifts one ShiftRows frame per round, the
implementation provides four conjugated variants
\code{mix\_columns\_0} through \code{mix\_columns\_3} that each absorb
the current frame, and the cycle closes every four rounds.  What
remain, and do permute the words, are boundary and key-schedule
corrections: \code{shift\_rows\_2} before the final round, and its
inverses at decryption's entry and on the key schedule's windows.  The key
schedule is pre-distorted to match, storing round key $j$ rotated into
its frame.  The S-box circuit has 113 gates---32 ANDs, 77 XORs, and 4
XNORs; the implementation realizes them as 32 \code{\&} and 81
\code{\^{}} operations, absorbing the XNORs' inversions into the key
schedule---so the stored keys also carry a compensating byte mask,
cancelled at each \code{add\_round\_key}.  Decryption runs the same machinery in reverse,
with the inverse S-box circuit taking the mask compensation on its
input instead of its output.  All of this---bit-level packing, frame
and mask distortions threaded through ten rounds and an 88-word key
schedule, iterator-based inner loops, subslice borrows---is what makes
the crate an exacting subject for extraction and proof, and a
representative one: it is real, shipped, optimized cryptographic Rust,
not code written to be verified.

\subsection{Provenance and mechanical audit}
\label{sec:casestudy-audit}

Our subject is vendored by hand from \code{aes} v0.9.1,
\code{src/soft/\allowbreak fixslice32.rs} (repository
\code{RustCrypto/\allowbreak block-ciphers}, tag \code{aes-v0.9.1}, commit
\code{507938c}), and the pristine upstream file is checked in beside it
so the adaptation is diffable forever.  The vendored copy began life
with several de-sugarings that the early toolchain required; as backend
and \charon{} support landed, a sequence of eleven restoration passes
replaced each de-sugared form with the verbatim upstream text---the
re-rolled encrypt and decrypt round loops, the
\code{iter\_mut()}/\code{zip} loops, the key schedule's subslice
borrows and \code{step\_by} fold, upstream's own function signatures,
and all thirteen upstream \code{debug\_assert!}s.  A script-verified,
whitespace- and comment-insensitive, function-by-function audit
keeps a classified inventory of the remaining differences.
At this writing the shared
round-operation and key-schedule bodies are statement-identical to
upstream; the rest is the adaptation layer around them.  The batch
drivers, the key schedule's signature, and one \code{inv\_bitslice}
initializer replace the types of the \code{cipher} crate dependency
we do not vendor with plain byte arrays (upstream's \code{Array}
blocks and the \code{FixsliceKeys128} alias; \code{default()}
initializers written out), and four added single-block entry
points---\code{encrypt}, \code{encrypt\_block}, \code{decrypt},
\code{decrypt\_block}, the functions the theorems name---wrap a batch
driver, duplicating the one block into both lanes and returning
lane~0.  Dropped scope: AES-192/256, the \code{cipher}-crate trait
implementations, and the untaken \code{cfg} path.  The theorems are
about the adapted copy; they transfer to shipped RustCrypto exactly
modulo these documented deltas.

\subsection{Extraction}
\label{sec:casestudy-extraction}

The crate goes through the carve-out pipeline of
\secref{sec:backend-charon}:

\begin{bcode}
charon rustc --preset=aeneas --monomorphize \textbackslash
    --monomorphize-mut=except-types --remove-adt-clauses \textbackslash
    --lift-associated-types='*' \textbackslash
    -- --edition=2021 aes_fixslice_encrypt.rs --crate-type=rlib
aeneas -backend acl2 -use-fuel -loops-to-rec aes_fixslice_encrypt.llbc
\end{bcode}

\noindent
From the 863-line vendored source this produces one generated book of
1{,}852 lines defining 74 functions, including the extracted
single-block entry points the main theorems are stated about:
\code{encrypt} and \code{decrypt}
each run the extracted \code{aes128\_key\_schedule} and then the
two-lane block function, mirroring how the upstream trait
implementations invoke the same internals.  The generated book
certifies as ordinary ACL2, with no axioms and no trust tags; every
handwritten proof book of \secref{sec:proofs} builds on it unchanged.

\section{Correctness Proofs}
\label{sec:proofs}

The main theorems equate the extracted \code{encrypt} and
\code{decrypt}---key schedule included---with the audited AES-128
specification in the ACL2 community books, for all keys and blocks:

\begin{bcode}
(defthm encrypt-correct
  (implies (and (aes::inp key) (aes::inp block))
           (equal (aes-fixslice-encrypt-encrypt 100 key block)
                  (ok (aes::aes-128-encrypt block key)))))

(defthm decrypt-correct
  (implies (and (aes::inp key) (aes::inp block))
           (equal (aes-fixslice-encrypt-decrypt 100 key block)
                  (ok (aes::aes-128-decrypt block key)))))
\end{bcode}

\noindent
Here \code{aes::inp} recognizes arbitrary 16-byte blocks, and
\code{100} is the concrete fuel.  The subjects are the crate's
single-block entry points (\secref{sec:casestudy-audit}): each expands
the key, runs the two-block batch driver with its block in both
lanes, and returns lane~0, so the equalities are single-block
statements, with the two-lane internals covered by component lemmas
along the way.  Because the conclusion is an
\code{ok} result, the theorems also establish that no execution path
fails: every one of the thirteen upstream assertions, every bounds
check, and every fuel decrement succeeds, for every input.  The
natural next theorem is correctness of the two-block batch: each
output lane equal to the specification of its own input.

\subsection{Architecture}
\label{sec:proofs-architecture}

\begin{figure}[t]
\centering
\begin{tikzpicture}[
  font=\scriptsize,
  layer/.style={draw, rounded corners=1pt, fill=gray!10, align=center,
                text width=58mm, inner sep=3pt},
  side/.style={draw, align=center, text width=34mm, inner sep=3pt},
  flow/.style={->, >=Stealth},
  node distance=3mm]
  \node[layer] (l1) {\textbf{extracted drivers}\\
    \code{encrypt}, \code{decrypt} (fueled loops)};
  \node[layer, below=of l1] (l2) {\textbf{collapse} to explicit round chains\\
    \code{cipher} $\mid$ \code{decipher}};
  \node[layer, below=of l2] (l3) {\textbf{push-ins}: ops become byte ops on
    16-byte lanes through \code{inv_bitslice}\\
    \code{cipherops} $\mid$ \code{decipherops}, \code{decoptypes}};
  \node[layer, below=of l3] (l4) {\textbf{mask/frame algebra}:
    $\oplus\code{63}$ masks, $\mathit{isr}^c$ frames\\
    \code{maskalg} $\mid$ \code{decmask}};
  \node[layer, below=of l4] (l5) {\textbf{round ladders}: after round $r$,
    lane $= \mathit{isr}^{c(r)}(\mbox{spec chain}_r)$\\
    \code{ladder} $\mid$ \code{decladder}};
  \node[layer, below=of l5] (l6) {\textbf{spec hop}: chain recurrence $=$
    \code{aes::cipher} $\mid$ \code{aes::invcipher}\\
    \code{final} $\mid$ \code{decfinal}};
  \node[draw, thick, below=of l6, align=center, text width=58mm] (thm)
    {\code{encrypt-correct} \quad \code{decrypt-correct}};
  \draw[flow] (l1) -- (l2);
  \draw[flow] (l2) -- (l3);
  \draw[flow] (l3) -- (l4);
  \draw[flow] (l4) -- (l5);
  \draw[flow] (l5) -- (l6);
  \draw[flow] (l6) -- (thm);
  \node[side, right=5mm of l3] (gl) {GL bit-blasts: S-box circuits,
    packing, through-packing op specs\\
    \code{round}, \code{subbytes}, \code{invops*}};
  \node[side, right=5mm of l5] (win) {key-schedule window facts\\
    \code{windows}, \code{keymain}};
  \draw[flow, gray!60!black] (gl.west) -- (l3.east);
  \draw[flow, gray!60!black] (gl.south west) -- (l4.east);
  \draw[flow, gray!60!black] (win.west) -- (l5.east);
\end{tikzpicture}
\caption{The proof architecture: each layer names its job and the
  encrypt~$\mid$~decrypt books that implement it.  Bit-level facts enter
  once, as GL bit-blasts, at the push-in and algebra layers; everything
  above and below is structured rewriting.}
\label{fig:proofarch}
\end{figure}
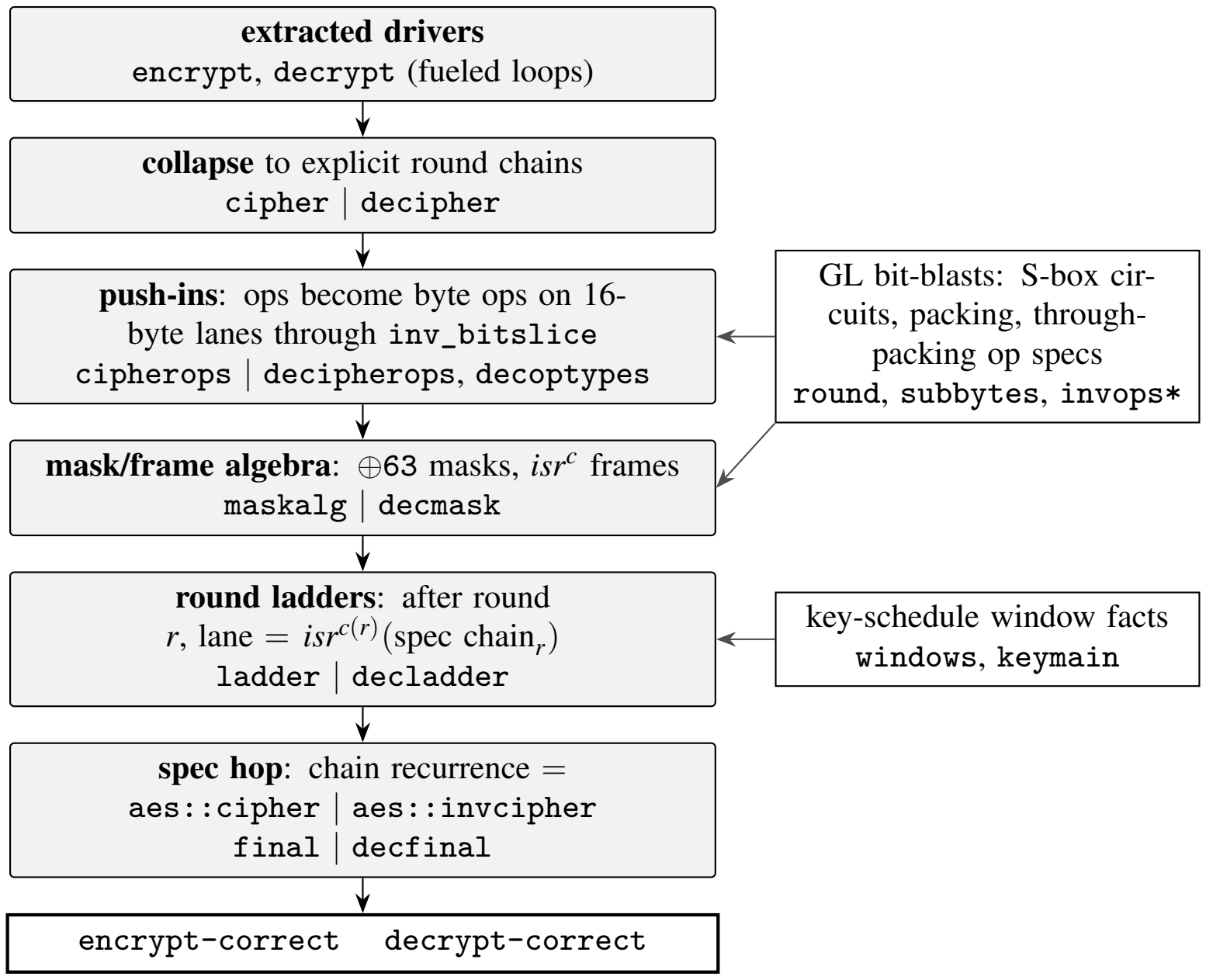

The proof is a stack of layers (\figref{fig:proofarch}), each stated in
the vocabulary the layer below establishes, with the decrypt stack a
structural mirror of the encrypt stack.  The \emph{collapse} layer
turns each fueled driver into an explicit chain of round operations:
the recursive loop function at fuel 100 is expanded once per
round, at each successively smaller fuel, in a deliberately minimal
theory, so the ten rounds unroll deterministically without the
rewriter exploring anything else.
The \emph{push-in} layer moves reasoning from the packed representation
to bytes: for each round operation \code{op}, a rule
$\code{inv\_bitslice}(\code{op}(s)) =
\textit{op-bytes}(\code{inv\_bitslice}(s))$ rewrites the chain into
per-lane byte transformations, where each \textit{op-bytes} is the
operation's byte-level specification.  The \emph{algebra} layer
normalizes the two fixslice distortions of \secref{sec:casestudy}: mask
lemmas move the S-box constant between state, keys, and round
operations, and frame lemmas telescope one ShiftRows per round through
the conjugated MixColumns variants.  The \emph{ladder} layer proves the
per-round invariant---after round $r$, a lane of the un-bitsliced state
is the byte-level specification chain in the ShiftRows frame of round
$r$---as nine explicit round lemmas plus a final one, no induction
needed.  The \emph{spec hop} layer, finally, is a fact about the
Kestrel specification alone: its cipher loop, read through the flat
16-byte representation, is exactly the ladder's chain recurrence, with
the extracted key schedule's windows already bridged to
\code{aes::keyexpansion}.

\subsection{GL where bits live, rewriting where structure lives}
\label{sec:proofs-gl}

Two proof styles carry the stack, with a deliberate division of labor.
Facts that are true \emph{because of bit-level computation}---what the
113-gate S-box circuit computes through the packing, that
\code{bitslice} and \code{inv\_bitslice} are inverses, what each
conjugated MixColumns variant does to a lane of bytes---are proved by
GL~\cite{gl} bit-blasting, as symbolic BDD computations over all $2^{256}$ packed
states or all $2^{128}$ byte lanes.  Everything else is structured
rewriting under pinned theories: collapses, push-in folds, mask and
frame algebra, ladders, and spec hops never open a bit-level
definition.

The blasts required their own engineering.  The forward MixColumns
facts certify with variables in natural order, but the conjugated
\emph{inverse} MixColumns facts---coefficients 9, 11, 13, 14 rather
than 1, 2, 3---exhausted memory under every book organization and
memoization-clearing discipline we tried.  The fix was a
variable \emph{ordering}: for the
variant conjugated into frame $c$, interleaving the sixteen byte
variables along the frame's diagonals makes each output column read
contiguous BDD variables, and the same blasts that died at seven
gigabytes certify in under a minute.  Memory discipline matters
elsewhere too: heavy blasts live in books with the slimmest possible
include chains, memoization tables are cleared between them, and the
heaviest blast in a session is sequenced last.  We could have used
Axe~\cite{axe} or a SAT back end, but that would have required a
trust tag, which we avoided with the GL engineering work.

\subsection{The decrypt mirror}
\label{sec:proofs-decrypt}

Decryption mirrors the encrypt stack layer for layer, but the mask
flows the other way, and the difference is instructive.  On the
encrypt side the state and the stored round keys both carry the S-box
constant, and the two cancel at each \code{add\_round\_key}.  On the
decrypt side the state is mask-free: each \code{add\_round\_key}
\emph{deposits} the key's mask, and the following
\code{inv\_sub\_bytes} \emph{consumes} it, because the inverse S-box
circuit expects the constant on its input.  So where the encrypt
algebra cancels masks across an exclusive-or, the decrypt algebra
associates the mask outward, commutes it through the conjugated inverse
MixColumns (whose coefficients also sum to 1, so the uniform mask is
fixed), and cancels it into the true inverse S-box map.  The frames
likewise telescope in reverse, and the final round key window is stored
unmasked and unrotated---so the last \code{add\_round\_key} lands lane
0 on the specification's output exactly.

\subsection{Probe, then prove}
\label{sec:proofs-probes}

The invariants above were discovered before they were proved.  For each
round operation, and then for each state of the round chains, we ran
the extracted code and the specification on FIPS-197 data and matched
the extracted value against a table of candidate spec stages under
every frame rotation and mask combination.  One row of the encrypt
table:

\begin{bcode}
after round 2 on the C.1 data, lane 0 of the un-bitsliced state is:
    chain\(_2\)?                       no
    isr(chain\(_2\))?                  no
    isr\(^{2}\)(chain\(_2\))?                match
    isr\(^{2}\)(chain\(_2\)) \(\oplus\) 63?            no
    \ccode{(frame 3 and the remaining mask variants: no)}
\end{bcode}

\noindent
Proved for every key and block, this row is \code{ladder-2}.  The
match table read off
the entire ladder invariant---including the frame schedule and exactly
where masks appear and vanish---after which each equation became a
lemma to certify, by GL if bit-level and by rewriting otherwise.  The
first run of the decrypt probe was also the extracted decrypt's first
end-to-end known-answer test.  We found this \emph{probe, then prove}
loop fast and robust: executability turned invariant discovery into
observation, and no discovered equation later failed to certify.

\subsection{The suite}
\label{sec:proofs-suite}

The complete development is 78 books: the generated book, the
handwritten proof stack, and books certifying FIPS-197 known-answer
vectors by execution---the Appendix~C.1 cipher vector in both
directions with round trips, and the Appendix~A.1 key-expansion
example against \code{aes::keyexpansion}.  All books are in
logic mode with no axioms, no \code{skip-proofs}, and no trust tags,
and the suite recertifies from scratch in about twelve minutes with two
parallel jobs in our development environment.


\section{An Executable MIR Semantics}
\label{sec:interpreter}

The verification of \secref{sec:proofs} is only as trustworthy as the
translation chain that produced the extracted functions.  Our second
line of assurance gives \mir{} itself a formal semantics in ACL2, so
the same compiled program can be read a second way, independently of
\aeneas{} and our backend; the two readings share \rustc{} and
\charon's translation of \mir{} into its serialized IR, though run
with different options (\figref{fig:pipeline}).

\subsection{The \mir{} subset and its semantics}
\label{sec:interpreter-semantics}

We formalize, as fixtypes and functions in the ACL2 community books, a
subset of \mir{} sufficient for the AES crate: values, places and their
projections, rvalues, statements, terminators, bodies, and a machine
state.  The interpreter is small-step at the statement and terminator
level, with big-step evaluation of operands, places, and rvalues, which
are functional.  Coverage follows the crate's own \mir{}, and the
interpreter handles a superset of what the crate exercises: six
terminator kinds (\code{Call}, \code{Assert}, \code{Return},
\code{SwitchInt}, \code{Goto}, \code{Unreachable}, plus the
\code{Abort} that \charon{} produces for diverging panic calls),
\code{Assign} statements and \code{StorageLive}/\code{StorageDead}
markers, eight rvalue forms, and twelve binary operators, including
the overflow-checked forms that \rustc{} emits by default in
unoptimized builds.  Thirty-three named standard-library functions are
given ACL2 models, twenty-three of which the imported AES program
calls---rotation, little-endian byte conversion, slice length and
range indexing with their bounds panics, \code{copy\_from\_slice}, the
\code{TryInto} slice-to-array conversion with \code{unwrap}, range
iteration (including \code{step\_by} and \code{rev}), mutable slice
iteration with \code{zip}, and XOR-assignment through a reference; the
two modeled panic entry points appear in the program only as
\code{Abort} terminators.  The model also fixes its operating
assumptions: a 64-bit target for \code{usize} (checked at import),
abort-on-panic with
unwind edges dropped at import, moves that read without
deinitializing, and no-op drops---each adequate for this crate, whose
\mir{} contains no drops (the importer rejects them) and which, like
any borrow-checked program, never reads a moved-from place.  The semantics is executable, and its pieces were
exercised by dedicated probe programs as they were added---development
checks, not part of the committed suite.

\subsection{Loading compiled \mir{}}
\label{sec:interpreter-loader}

The interpreter runs the actual crate.  \charon{}, run without
monomorphization or any of the extraction pipeline's reshaping flags,
but on \rustc's later, runtime-phase \mir{} (\code{-{}-mir elaborated},
after drop elaboration), translates the crate's \mir{} into its
unstructured IR and serializes it as 6.9\,MB of ULLBC JSON,
normalization passes included (storage markers, pointer metadata, unit
returns); an ACL2 importer turns that into a program value.  The
importer first expands \charon's serialization sharing (each shared
value is written in full at its first occurrence and referenced by id
afterwards; 19{,}249 markers in the AES dump),
then maps JSON into the \mir{} fixtypes with nil-tolerant navigation
functions whose termination ACL2
accepts after a handful of linear lemmas---a reusable pattern for
recursion over semi-structured input.  A
classifier names crate functions by identifier and standard-library
declarations by implementation self-type and trait; because nothing is
monomorphized, one generic \code{Index} implementation serves every
slice-index call, so the standard-library model to invoke is chosen
per call site from the call's generic arguments.
The whole import runs in under a second; an
import test book parses the committed sample at certification time and
checks that the result is exactly the program fixture the interpreter
tests run on.

\subsection{Running AES}
\label{sec:interpreter-running}

The interpreter runs the imported crate end to end: \code{encrypt}
reproduces the FIPS-197 ciphertexts of Appendix~C.1 and Appendix~B
byte for byte, and \code{decrypt} inverts both.  The vector constants
are the ones the specification's own test book uses.  Sixty-six further
inputs, two corner cases and sixty-four pseudorandom key/block pairs
generated in-book, are checked differentially: the interpreted
\code{encrypt} agrees on every one with \code{aes::aes-128-encrypt}
itself, the same specification function that the theorems of
\secref{sec:proofs} equate the Aeneas extraction to, and the
interpreted \code{decrypt} inverts the pseudorandom ciphertexts.
One interpreted encryption, 83{,}602 machine steps with each
standard-library call a single step, takes about a quarter of a second.

During development, running the real crate exposed one semantic gap,
in iterator conversion: \code{add\_round\_key} zips against a bare
slice, relying on the standard library's \code{zip} to convert it to
an iterator (\code{IntoIterator}) internally---a conversion the
interpreter had not modeled.  The crate also required the
\code{Abort} terminator and slice-window dereferences, which the unit
probes had not needed.

\subsection{What this adds to the assurance case}
\label{sec:interpreter-assurance}

The two readings of the compiled crate agree: one is proved equal
to the specification for all inputs, the other reproduces the
specification on the tested vectors.  The readings share \rustc{} up
to promoted \mir{} and \charon's translation of \mir{} into its IR,
run with different options: the extraction reads promoted \mir{},
which \charon{} monomorphizes and restructures, while the interpreter
reads the later runtime \mir{}, unmonomorphized.  The remaining stages
are not shared: \charon's restructuring, \aeneas's borrow resolution,
and our backend on one side; \rustc's lowering to runtime \mir{}, our
importer, interpreter, and standard-library models on the other.
Agreement on the tested vectors is therefore evidence against errors
in all of these---evidence on those inputs, not a proof for all of
them.  The point generalizes beyond extraction: automation-first tools
meet Rust at the same level---Kani, for instance, translates the
\mir{} of each proof harness, and of the code it reaches, into CBMC's
GOTO programs through a translation that is itself
trusted~\cite{kani}---so an independently tested \mir{} semantics
could serve the ecosystem, not only our pipeline.  The remaining steps
are to validate the \mir{} semantics itself by differential testing
against Miri~\cite{miri}, and to replace testing by proof---either
proving the interpreted \mir{} equal to the extracted functions
(translation validation), or proving it equal to the specification
directly (\secref{sec:future}).

\section{Related Work}
\label{sec:related}

Rust verification is an active field.  RustBelt~\cite{rustbelt} gave
the language's ownership discipline its foundational semantic model.
Most practical tools verify Rust \emph{in place}, with specifications
embedded in the source: Prusti~\cite{prusti} builds on Viper,
Creusot~\cite{creusot} translates to Why3, and Verus~\cite{verus}
extends Rust itself with a verification dialect; Kani~\cite{kani} model-checks
Rust by translating the \mir{} of each proof harness, and of the code
it reaches, into CBMC's GOTO programs, with function and
loop contracts extending its bounded core, and RefinedRust~\cite{refinedrust} derives
foundational proofs in Iris.  Miri~\cite{miri}, the Rust project's
\mir{} interpreter, serves the ecosystem as a de facto dynamic semantics---and
serves us as the differential-testing target for ours.  A second school
\emph{extracts} Rust into a prover's native language.  The prior path
into ACL2 is Hardin's Restricted Algorithmic Rust
(RAR)~\cite{hardin-rar,hardin-dlx}: programs are written in a
restricted subset of Rust, transpiled source-to-source into Restricted
Algorithmic C, and reach ACL2 through the RAC translator of industrial
floating-point practice, an approach demonstrated on array-backed data
structures, cryptographic routines, and Knuth's Dancing Links.  Where
RAR asks the program to be written in the subset, our pipeline
consumes what the ecosystem already ships, borrows included.  In the
same school, hax~\cite{hax} translates a restricted Rust subset for
security-critical code (mutation is supported; mutable borrows are
restricted), and \aeneas~\cite{aeneas}, on which we
build, handles borrows themselves by translating them away, with
backends for F\(^*\), Rocq, HOL4, and Lean.  Our backend adds an
untyped, first-order target to that family, which is what forces the
monomorphization carve-out and the iterator defunctionalization of
\secref{sec:backend}---and what buys ACL2's executability and
industrial-strength rewriting for the proofs.

Verified AES implementations have a long history.  Ours joins a lineage
attached to this same ACL2 specification: with the Axe
toolkit~\cite{axe,axe-jvm}, JVM bytecode and x86 implementations of AES were
proved equivalent to it, and the present work adds fixsliced Rust as a
third verified implementation family (with Axe over our \mir{}
semantics as a prospective fourth route, \secref{sec:future}).
Elsewhere, SAW~\cite{saw} verifies AES implementations against Cryptol
specifications by symbolic execution, and projects like
HACL*~\cite{hacl} take the complementary clean-slate approach, writing
new cryptographic code in verification-first languages.  Our
distinguishing constraint is that the subject is shipped, third-party,
optimization-heavy code, verified essentially as-is under a mechanical
audit against upstream.

Rust and \mir{} have also been formalized directly.  In the K
framework~\cite{kframework}, two contemporaneous 2018 semantics made
source-level subsets executable---KRust~\cite{krust} and K-Rust, since
grown into RustSEM~\cite{rustsem}, whose ownership-and-borrowing model
is validated against the compiler on around 700 tests---and
KMIR~\cite{kmir} now gives the compiler's Stable \mir{} JSON export a
K semantics with concrete and symbolic execution.  Of the
existing efforts, KMIR is the nearest relative of our
loader-plus-interpreter.  Calculi
such as Oxide~\cite{oxide} and Featherweight
Rust~\cite{featherweight-rust} distill the borrow checker for
metatheory.  The Rust project itself maintains
MiniRust~\cite{minirust}, a precise specification pitched just above
\mir{}, and \code{a-mir-formality}~\cite{a-mir-formality}, a model of
\mir{} and the trait system, while the Stacked and Tree Borrows
aliasing models~\cite{stacked-borrows,tree-borrows} supply the rules
Miri enforces on unsafe code.

Finally, the \mir{} interpreter continues ACL2's long tradition of
executable formal semantics used for code proofs---the x86
ISA~\cite{x86isa}, RISC-V~\cite{rv32i}, and the Yul intermediate
language~\cite{yul} being recent and classic examples---brought here to
a compiler's internal representation, with translation
validation~\cite{translation-validation} as the intended endgame for
connecting the two readings of a program.

\section{Future Work}
\label{sec:future}

Two engineering items continue the current arc.  \emph{Complete
de-vendoring}: whole-crate extraction would retire the vendored copy
entirely, and the residual driver-signature delta of
\secref{sec:casestudy-audit} dissolves once the \code{cipher}-crate API
can be consumed.  \emph{Guard verification}: the suite is logic mode
with no axioms, \code{skip-proofs}, or trust tags, but the generated
books declare no guards; emitting real \code{:guard} annotations (for
example, \code{unsigned-byte-p} argument types) and discharging the
call-site obligations would add well-formedness checking and execution
efficiency.

The larger program strengthens \figref{fig:pipeline} arrow by arrow.
The \mir{} semantics itself will be validated by differential testing
against Miri~\cite{miri}, the Rust project's \mir{} interpreter.  Testing
then gives way to proof: using the Axe equivalence checker~\cite{axe}
to prove the interpreted \mir{} for AES equal to the ACL2 AES-128
specification would upgrade the figure's dashed arrow to a doubled
one---Axe's third AES representation, after JVM bytecode and x86---and
proving the interpreted \mir{} equal to the extracted functions
(translation validation~\cite{translation-validation}) would remove
Aeneas and our backend from the trusted base per program.  The \mir{}
path is also the opening to \emph{unsafe} Rust, which \aeneas{}
excludes by design, resting as it does on the borrow checker's
guarantees.  A planned byte-level memory model, with raw-pointer
operations, will let the interpreter, and the same Axe equivalence,
cover unsafe code.

Finally, the chain extends beyond \mir{} in both directions.  Above it,
a formal model of the Rust front end is underway---executable, tested
specifications of Rust's lexical grammar and lexer, including token
trees, exist today---toward independently checking \rustc's translation
from source to \mir{}.  Below it, Axe can lift the \emph{compiled} AES
binary from RISC-V machine code to logic, using ACL2's executable
RISC-V model~\cite{rv32i}, and prove that equal to the same
specification---checking \rustc's back half just as the front-end model
checks its front half.  The same AES-128 specification then anchors
verified readings of the same program at every level from source to
binary.

\section{Conclusion}
\label{sec:conclusion}

There is now a working path from shipped, third-party Rust code to
ACL2 theorems, and
it has been walked end to end on a demanding subject: a shipped,
optimization-heavy, bitsliced AES-128, verified in both directions
against a specification with a decade of prior use, with an executable
\mir{} semantics providing an independent reading of the same compiled
program.  Beyond the theorems, we hope the reusable pieces
travel: the mechanical vendoring audit as a discipline for verifying
third-party code essentially as-is,
the GL-versus-rewriting division of labor and its memory
discipline, and the probe-then-prove loop that turns executable
specifications into a tool for discovering invariants.

Supporting materials accompany the submission, and the whole pipeline
is reproducible from a pinned toolchain.  The extraction and the
complete book suite---the generated book, the proof stack, and the
known-answer tests---build and certify from scratch inside a published
development-environment image~\cite{devenv} that fixes the exact
\charon{} fork, \aeneas{} branch, and ACL2 build together with the
Kestrel certified books; re-running the extraction there reproduces the
generated books byte-for-byte, and the full suite then certifies.  The
\mir{} semantics and importer, with the serialized crate sample and
its end-to-end tests, are part of the ACL2 community books' Rust
development (\code{master}, commit \code{b652707d},
\code{books/kestrel/rust})~\cite{acl2-code}.  Appendix~\ref{app:artifact}
records the exact identifiers, the commands, the expected output, and
the measured cost.

\bibliographystyle{eptcs}
\bibliography{paper}

\begin{thebibliography}{10}
\providecommand{\bibitemdeclare}[2]{}
\providecommand{\surnamestart}{}
\providecommand{\surnameend}{}
\providecommand{\urlprefix}{Available at }
\providecommand{\url}[1]{\texttt{#1}}
\providecommand{\href}[2]{\texttt{#2}}
\providecommand{\urlalt}[2]{\href{#1}{#2}}
\providecommand{\doi}[1]{doi:\urlalt{https://doi.org/#1}{#1}}
\providecommand{\eprint}[1]{arXiv:\urlalt{https://arxiv.org/abs/#1}{#1}}
\providecommand{\bibinfo}[2]{#2}

\bibitemdeclare{misc}{acl2-code}
\bibitem{acl2-code}
\bibinfo{author}{\surnamestart {ACL2 Community}\surnameend}:
  \emph{\bibinfo{title}{{ACL2} Community Books}}.
\newblock \bibinfo{howpublished}{\url{https://github.com/acl2/acl2}}.

\bibitemdeclare{article}{fixslicing}
\bibitem{fixslicing}
\bibinfo{author}{Alexandre \surnamestart Adomnicai\surnameend} \&
  \bibinfo{author}{Thomas \surnamestart Peyrin\surnameend}
  (\bibinfo{year}{2020}): \emph{\bibinfo{title}{Fixslicing {AES}-like Ciphers:
  New bitsliced {AES} speed records on {ARM}-{C}ortex {M} and {RISC-V}}}.
\newblock {\slshape \bibinfo{journal}{IACR Transactions on Cryptographic
  Hardware and Embedded Systems}} \bibinfo{volume}{2021}(\bibinfo{number}{1}),
  pp. \bibinfo{pages}{402--425}, \doi{10.46586/tches.v2021.i1.402-425}.
\newblock \bibinfo{note}{Artifact available at
  \url{https://artifacts.iacr.org/tches/2021/a6}}.

\bibitemdeclare{article}{prusti}
\bibitem{prusti}
\bibinfo{author}{Vytautas \surnamestart Astrauskas\surnameend},
  \bibinfo{author}{Peter \surnamestart M{\"u}ller\surnameend},
  \bibinfo{author}{Federico \surnamestart Poli\surnameend} \&
  \bibinfo{author}{Alexander~J. \surnamestart Summers\surnameend}
  (\bibinfo{year}{2019}): \emph{\bibinfo{title}{Leveraging {Rust} Types for
  Modular Specification and Verification}}.
\newblock {\slshape \bibinfo{journal}{Proceedings of the ACM on Programming
  Languages}} \bibinfo{volume}{3}(\bibinfo{number}{OOPSLA}),
  \doi{10.1145/3360573}.

\bibitemdeclare{inproceedings}{hax}
\bibitem{hax}
\bibinfo{author}{Karthikeyan \surnamestart Bhargavan\surnameend},
  \bibinfo{author}{Maxime \surnamestart Buyse\surnameend},
  \bibinfo{author}{Lucas \surnamestart Franceschino\surnameend},
  \bibinfo{author}{Lasse~Letager \surnamestart Hansen\surnameend},
  \bibinfo{author}{Franziskus \surnamestart Kiefer\surnameend},
  \bibinfo{author}{Jonas \surnamestart Schneider-Bensch\surnameend} \&
  \bibinfo{author}{Bas \surnamestart Spitters\surnameend}
  (\bibinfo{year}{2025}): \emph{\bibinfo{title}{hax: Verifying
  Security-Critical {Rust} Software Using Multiple Provers}}.
\newblock In: {\slshape \bibinfo{booktitle}{Verified Software: Theories, Tools
  and Experiments (VSTTE 2024)}}, {\slshape \bibinfo{series}{LNCS}}
  \bibinfo{volume}{15525}, \bibinfo{publisher}{Springer},
  \doi{10.1007/978-3-031-86695-1_7}.

\bibitemdeclare{article}{yul}
\bibitem{yul}
\bibinfo{author}{Alessandro \surnamestart Coglio\surnameend} \&
  \bibinfo{author}{Eric \surnamestart McCarthy\surnameend}
  (\bibinfo{year}{2025}): \emph{\bibinfo{title}{A Formalization of the {Yul}
  Language and Some Verified {Yul} Code Transformations}}.
\newblock {\slshape \bibinfo{journal}{Electronic Proceedings in Theoretical
  Computer Science}} \bibinfo{volume}{423}, \doi{10.4204/EPTCS.423.8}.
\newblock \bibinfo{note}{Proceedings of the 19th ACL2 Workshop}.

\bibitemdeclare{misc}{kani}
\bibitem{kani}
\bibinfo{author}{R{\'e}mi \surnamestart Delmas\surnameend},
  \bibinfo{author}{Zyad \surnamestart Hassan\surnameend},
  \bibinfo{author}{Qinheping \surnamestart Hu\surnameend},
  \bibinfo{author}{Rahul \surnamestart Kumar\surnameend},
  \bibinfo{author}{Felipe~R. \surnamestart Monteiro\surnameend},
  \bibinfo{author}{Thanh \surnamestart Nguyen\surnameend},
  \bibinfo{author}{Adri{\'a}n \surnamestart Palacios\surnameend},
  \bibinfo{author}{Celina \surnamestart Val\surnameend},
  \bibinfo{author}{Michael \surnamestart Tautschnig\surnameend},
  \bibinfo{author}{Justus \surnamestart Adam\surnameend},
  \bibinfo{author}{Daniel \surnamestart Schwartz-Narbonne\surnameend} \&
  \bibinfo{author}{Carolyn \surnamestart Zech\surnameend}
  (\bibinfo{year}{2026}): \emph{\bibinfo{title}{Kani: A Model Checker for
  {Rust}}}.
\newblock \bibinfo{note}{ArXiv:2607.01504; to appear at ASE 2026, Industry
  Showcase}.

\bibitemdeclare{inproceedings}{creusot}
\bibitem{creusot}
\bibinfo{author}{Xavier \surnamestart Denis\surnameend},
  \bibinfo{author}{Jacques-Henri \surnamestart Jourdan\surnameend} \&
  \bibinfo{author}{Claude \surnamestart March{\'e}\surnameend}
  (\bibinfo{year}{2022}): \emph{\bibinfo{title}{{Creusot}: A Foundry for the
  Deductive Verification of {Rust} Programs}}.
\newblock In: {\slshape \bibinfo{booktitle}{Formal Methods and Software
  Engineering (ICFEM 2022)}}, \bibinfo{publisher}{Springer}, pp.
  \bibinfo{pages}{90--105}, \doi{10.1007/978-3-031-17244-1_6}.

\bibitemdeclare{inproceedings}{saw}
\bibitem{saw}
\bibinfo{author}{Robert \surnamestart Dockins\surnameend},
  \bibinfo{author}{Adam \surnamestart Foltzer\surnameend}, \bibinfo{author}{Joe
  \surnamestart Hendrix\surnameend}, \bibinfo{author}{Brian \surnamestart
  Huffman\surnameend}, \bibinfo{author}{Dylan \surnamestart McNamee\surnameend}
  \& \bibinfo{author}{Aaron \surnamestart Tomb\surnameend}
  (\bibinfo{year}{2016}): \emph{\bibinfo{title}{Constructing Semantic Models of
  Programs with the Software Analysis Workbench}}.
\newblock In: {\slshape \bibinfo{booktitle}{Verified Software: Theories, Tools,
  and Experiments (VSTTE 2016)}}, {\slshape \bibinfo{series}{LNCS}}
  \bibinfo{volume}{9971}, \bibinfo{publisher}{Springer},
  \doi{10.1007/978-3-319-48869-1_5}.

\bibitemdeclare{article}{refinedrust}
\bibitem{refinedrust}
\bibinfo{author}{Lennard \surnamestart G{\"a}her\surnameend},
  \bibinfo{author}{Michael \surnamestart Sammler\surnameend},
  \bibinfo{author}{Ralf \surnamestart Jung\surnameend},
  \bibinfo{author}{Robbert \surnamestart Krebbers\surnameend} \&
  \bibinfo{author}{Derek \surnamestart Dreyer\surnameend}
  (\bibinfo{year}{2024}): \emph{\bibinfo{title}{{RefinedRust}: A Type System
  for High-Assurance Verification of {Rust} Programs}}.
\newblock {\slshape \bibinfo{journal}{Proceedings of the ACM on Programming
  Languages}} \bibinfo{volume}{8}(\bibinfo{number}{PLDI}),
  \doi{10.1145/3656422}.

\bibitemdeclare{incollection}{x86isa}
\bibitem{x86isa}
\bibinfo{author}{Shilpi \surnamestart Goel\surnameend},
  \bibinfo{author}{Warren~A. \surnamestart Hunt\surnameend, Jr.} \&
  \bibinfo{author}{Matt \surnamestart Kaufmann\surnameend}
  (\bibinfo{year}{2017}): \emph{\bibinfo{title}{Engineering a Formal,
  Executable x86 {ISA} Simulator for Software Verification}}.
\newblock In: {\slshape \bibinfo{booktitle}{Provably Correct Systems}},
  \bibinfo{publisher}{Springer}, \doi{10.1007/978-3-319-48628-4_8}.

\bibitemdeclare{article}{hardin-rar}
\bibitem{hardin-rar}
\bibinfo{author}{David~S. \surnamestart Hardin\surnameend}
  (\bibinfo{year}{2022}): \emph{\bibinfo{title}{Hardware/Software Co-Assurance
  using the {Rust} Programming Language and {ACL2}}}.
\newblock {\slshape \bibinfo{journal}{Electronic Proceedings in Theoretical
  Computer Science}} \bibinfo{volume}{359}, pp. \bibinfo{pages}{202--216},
  \doi{10.4204/EPTCS.359.16}.

\bibitemdeclare{article}{hardin-dlx}
\bibitem{hardin-dlx}
\bibinfo{author}{David~S. \surnamestart Hardin\surnameend}
  (\bibinfo{year}{2023}): \emph{\bibinfo{title}{Verification of a {Rust}
  Implementation of {Knuth}'s Dancing Links using {ACL2}}}.
\newblock {\slshape \bibinfo{journal}{Electronic Proceedings in Theoretical
  Computer Science}} \bibinfo{volume}{393}, pp. \bibinfo{pages}{161--174},
  \doi{10.4204/EPTCS.393.13}.

\bibitemdeclare{inproceedings}{charon-paper}
\bibitem{charon-paper}
\bibinfo{author}{Son \surnamestart Ho\surnameend}, \bibinfo{author}{Guillaume
  \surnamestart Boisseau\surnameend}, \bibinfo{author}{Lucas \surnamestart
  Franceschino\surnameend}, \bibinfo{author}{Yoann \surnamestart
  Prak\surnameend}, \bibinfo{author}{Aymeric \surnamestart Fromherz\surnameend}
  \& \bibinfo{author}{Jonathan \surnamestart Protzenko\surnameend}
  (\bibinfo{year}{2025}): \emph{\bibinfo{title}{Charon: An Analysis Framework
  for {Rust}}}.
\newblock In: {\slshape \bibinfo{booktitle}{Computer Aided Verification
  (CAV)}}, \doi{10.1007/978-3-031-98685-7_18}.

\bibitemdeclare{article}{aeneas}
\bibitem{aeneas}
\bibinfo{author}{Son \surnamestart Ho\surnameend} \& \bibinfo{author}{Jonathan
  \surnamestart Protzenko\surnameend} (\bibinfo{year}{2022}):
  \emph{\bibinfo{title}{Aeneas: {Rust} Verification by Functional
  Translation}}.
\newblock {\slshape \bibinfo{journal}{Proceedings of the ACM on Programming
  Languages}} \bibinfo{volume}{6}(\bibinfo{number}{ICFP}),
  \doi{10.1145/3547647}.

\bibitemdeclare{article}{stacked-borrows}
\bibitem{stacked-borrows}
\bibinfo{author}{Ralf \surnamestart Jung\surnameend},
  \bibinfo{author}{Hoang-Hai \surnamestart Dang\surnameend},
  \bibinfo{author}{Jeehoon \surnamestart Kang\surnameend} \&
  \bibinfo{author}{Derek \surnamestart Dreyer\surnameend}
  (\bibinfo{year}{2020}): \emph{\bibinfo{title}{Stacked Borrows: An Aliasing
  Model for {Rust}}}.
\newblock {\slshape \bibinfo{journal}{Proceedings of the ACM on Programming
  Languages}} \bibinfo{volume}{4}(\bibinfo{number}{POPL}),
  \doi{10.1145/3371109}.

\bibitemdeclare{article}{rustbelt}
\bibitem{rustbelt}
\bibinfo{author}{Ralf \surnamestart Jung\surnameend},
  \bibinfo{author}{Jacques-Henri \surnamestart Jourdan\surnameend},
  \bibinfo{author}{Robbert \surnamestart Krebbers\surnameend} \&
  \bibinfo{author}{Derek \surnamestart Dreyer\surnameend}
  (\bibinfo{year}{2018}): \emph{\bibinfo{title}{{RustBelt}: Securing the
  Foundations of the {Rust} Programming Language}}.
\newblock {\slshape \bibinfo{journal}{Proceedings of the ACM on Programming
  Languages}} \bibinfo{volume}{2}(\bibinfo{number}{POPL}),
  \doi{10.1145/3158154}.

\bibitemdeclare{article}{miri}
\bibitem{miri}
\bibinfo{author}{Ralf \surnamestart Jung\surnameend}, \bibinfo{author}{Benjamin
  \surnamestart Kimock\surnameend}, \bibinfo{author}{Christian \surnamestart
  Poveda\surnameend}, \bibinfo{author}{Eduardo~S{\'a}nchez \surnamestart
  Mu{\~n}oz\surnameend}, \bibinfo{author}{Oli \surnamestart Scherer\surnameend}
  \& \bibinfo{author}{Qian \surnamestart Wang\surnameend}
  (\bibinfo{year}{2026}): \emph{\bibinfo{title}{Miri: Practical Undefined
  Behavior Detection for {Rust}}}.
\newblock {\slshape \bibinfo{journal}{Proceedings of the ACM on Programming
  Languages}} \bibinfo{volume}{10}(\bibinfo{number}{POPL}),
  \doi{10.1145/3776690}.

\bibitemdeclare{misc}{minirust}
\bibitem{minirust}
\bibinfo{author}{Ralf \surnamestart Jung\surnameend} et~al.:
  \emph{\bibinfo{title}{{MiniRust}: A Precise Specification for ``{Rust}
  lite\,/\,{MIR} plus''}}.
\newblock \bibinfo{howpublished}{\url{https://github.com/minirust/minirust}}.

\bibitemdeclare{article}{rustsem}
\bibitem{rustsem}
\bibinfo{author}{Shuanglong \surnamestart Kan\surnameend}, \bibinfo{author}{Zhe
  \surnamestart Chen\surnameend}, \bibinfo{author}{David \surnamestart
  San{\'a}n\surnameend} \& \bibinfo{author}{Yang \surnamestart Liu\surnameend}
  (\bibinfo{year}{2024}): \emph{\bibinfo{title}{Formally Understanding {Rust}'s
  Ownership and Borrowing System at the Memory Level}}.
\newblock {\slshape \bibinfo{journal}{Formal Methods in System Design}}
  \bibinfo{volume}{64}, pp. \bibinfo{pages}{200--236},
  \doi{10.1007/s10703-024-00460-3}.

\bibitemdeclare{book}{acl2-book}
\bibitem{acl2-book}
\bibinfo{author}{Matt \surnamestart Kaufmann\surnameend},
  \bibinfo{author}{Panagiotis \surnamestart Manolios\surnameend} \&
  \bibinfo{author}{J~Strother \surnamestart Moore\surnameend}
  (\bibinfo{year}{2000}): \emph{\bibinfo{title}{Computer-Aided Reasoning: An
  Approach}}.
\newblock \bibinfo{publisher}{Kluwer Academic Publishers},
  \doi{10.1007/978-1-4615-4449-4}.

\bibitemdeclare{article}{rv32i}
\bibitem{rv32i}
\bibinfo{author}{Carl \surnamestart Kwan\surnameend} (\bibinfo{year}{2025}):
  \emph{\bibinfo{title}{{RV32I} in {ACL2}}}.
\newblock {\slshape \bibinfo{journal}{Electronic Proceedings in Theoretical
  Computer Science}} \bibinfo{volume}{423}, pp. \bibinfo{pages}{46--50},
  \doi{10.4204/EPTCS.423.4}.

\bibitemdeclare{article}{verus}
\bibitem{verus}
\bibinfo{author}{Andrea \surnamestart Lattuada\surnameend},
  \bibinfo{author}{Travis \surnamestart Hance\surnameend},
  \bibinfo{author}{Chanhee \surnamestart Cho\surnameend},
  \bibinfo{author}{Matthias \surnamestart Brun\surnameend},
  \bibinfo{author}{Isitha \surnamestart Subasinghe\surnameend},
  \bibinfo{author}{Yi~\surnamestart Zhou\surnameend}, \bibinfo{author}{Jon
  \surnamestart Howell\surnameend}, \bibinfo{author}{Bryan \surnamestart
  Parno\surnameend} \& \bibinfo{author}{Chris \surnamestart
  Hawblitzel\surnameend} (\bibinfo{year}{2023}): \emph{\bibinfo{title}{Verus:
  Verifying {Rust} Programs using Linear Ghost Types}}.
\newblock {\slshape \bibinfo{journal}{Proceedings of the ACM on Programming
  Languages}} \bibinfo{volume}{7}(\bibinfo{number}{OOPSLA1}),
  \doi{10.1145/3586037}.

\bibitemdeclare{misc}{a-mir-formality}
\bibitem{a-mir-formality}
\bibinfo{author}{Nicholas~D. \surnamestart Matsakis\surnameend} et~al.:
  \emph{\bibinfo{title}{\code{a-mir-formality}: A Model of {MIR} and the {Rust}
  Type/Trait System}}.
\newblock
  \bibinfo{howpublished}{\url{https://github.com/rust-lang/a-mir-formality}}.

\bibitemdeclare{misc}{devenv}
\bibitem{devenv}
\bibinfo{author}{Eric \surnamestart McCarthy\surnameend}
  (\bibinfo{year}{2026}): \emph{\bibinfo{title}{A Reproducible Development
  Environment for the {Aeneas} {ACL2} Backend}}.
\newblock
  \bibinfo{howpublished}{\url{https://github.com/bendyarm/aeneas-acl2-devenv}},
  \doi{10.5281/zenodo.22365956}.
\newblock \bibinfo{note}{Prebuilt image
  \texttt{ghcr.io/bendyarm/aeneas-acl2-dev}, built by continuous integration
  from pinned toolchain commits}.

\bibitemdeclare{misc}{fips197}
\bibitem{fips197}
\bibinfo{author}{\surnamestart {National Institute of Standards and
  Technology}\surnameend} (\bibinfo{year}{2001}):
  \emph{\bibinfo{title}{Advanced Encryption Standard ({AES})}}.
\newblock \bibinfo{howpublished}{FIPS PUB 197}.

\bibitemdeclare{article}{featherweight-rust}
\bibitem{featherweight-rust}
\bibinfo{author}{David~J. \surnamestart Pearce\surnameend}
  (\bibinfo{year}{2021}): \emph{\bibinfo{title}{A Lightweight Formalism for
  Reference Lifetimes and Borrowing in {Rust}}}.
\newblock {\slshape \bibinfo{journal}{ACM Transactions on Programming Languages
  and Systems}} \bibinfo{volume}{43}, \doi{10.1145/3443420}.

\bibitemdeclare{inproceedings}{translation-validation}
\bibitem{translation-validation}
\bibinfo{author}{Amir \surnamestart Pnueli\surnameend},
  \bibinfo{author}{Michael \surnamestart Siegel\surnameend} \&
  \bibinfo{author}{Eli \surnamestart Singerman\surnameend}
  (\bibinfo{year}{1998}): \emph{\bibinfo{title}{Translation Validation}}.
\newblock In: {\slshape \bibinfo{booktitle}{Tools and Algorithms for the
  Construction and Analysis of Systems (TACAS)}}, {\slshape
  \bibinfo{series}{LNCS}} \bibinfo{volume}{1384},
  \bibinfo{publisher}{Springer}, \doi{10.1007/BFb0054170}.

\bibitemdeclare{article}{kframework}
\bibitem{kframework}
\bibinfo{author}{Grigore \surnamestart Ro{\c{s}}u\surnameend} \&
  \bibinfo{author}{Traian~Florin \surnamestart
  {\c{S}}erb{\u{a}}nu{\c{t}}{\u{a}}\surnameend} (\bibinfo{year}{2010}):
  \emph{\bibinfo{title}{An Overview of the {K} Semantic Framework}}.
\newblock {\slshape \bibinfo{journal}{Journal of Logic and Algebraic
  Programming}} \bibinfo{volume}{79}(\bibinfo{number}{6}), pp.
  \bibinfo{pages}{397--434}, \doi{10.1016/j.jlap.2010.03.012}.

\bibitemdeclare{misc}{kmir}
\bibitem{kmir}
\bibinfo{author}{\surnamestart {Runtime Verification}\surnameend}
  (\bibinfo{year}{2023}): \emph{\bibinfo{title}{Introducing {KMIR}: Concrete
  and Symbolic Execution of {Rust} {MIR}}}.
\newblock
  \bibinfo{howpublished}{\url{https://runtimeverification.com/blog/introducing-kmir}}.
\newblock \bibinfo{note}{Semantics at
  \url{https://github.com/runtimeverification/mir-semantics}}.

\bibitemdeclare{misc}{rustcrypto-aes}
\bibitem{rustcrypto-aes}
\bibinfo{author}{\surnamestart {RustCrypto Developers}\surnameend}:
  \emph{\bibinfo{title}{{RustCrypto}: \code{aes} crate, version 0.9.1}}.
\newblock
  \bibinfo{howpublished}{\url{https://github.com/RustCrypto/block-ciphers}}.

\bibitemdeclare{phdthesis}{axe}
\bibitem{axe}
\bibinfo{author}{Eric~Whitman \surnamestart Smith\surnameend}
  (\bibinfo{year}{2011}): \emph{\bibinfo{title}{Axe: An Automated Formal
  Equivalence Checking Tool for Programs}}.
\newblock Ph.D. thesis, \bibinfo{school}{Stanford University}.
\newblock \bibinfo{note}{\url{https://www.kestrel.edu/research/axe/}}.

\bibitemdeclare{inproceedings}{axe-jvm}
\bibitem{axe-jvm}
\bibinfo{author}{Eric~Whitman \surnamestart Smith\surnameend} \&
  \bibinfo{author}{David~L. \surnamestart Dill\surnameend}
  (\bibinfo{year}{2008}): \emph{\bibinfo{title}{Automatic Formal Verification
  of Block Cipher Implementations}}.
\newblock In: {\slshape \bibinfo{booktitle}{Formal Methods in Computer-Aided
  Design (FMCAD 2008)}}, \bibinfo{publisher}{IEEE},
  \doi{10.1109/FMCAD.2008.ECP.10}.

\bibitemdeclare{article}{gl}
\bibitem{gl}
\bibinfo{author}{Sol \surnamestart Swords\surnameend} \& \bibinfo{author}{Jared
  \surnamestart Davis\surnameend} (\bibinfo{year}{2011}):
  \emph{\bibinfo{title}{Bit-Blasting {ACL2} Theorems}}.
\newblock {\slshape \bibinfo{journal}{Electronic Proceedings in Theoretical
  Computer Science}} \bibinfo{volume}{70}, pp. \bibinfo{pages}{84--102},
  \doi{10.4204/EPTCS.70.7}.

\bibitemdeclare{article}{tree-borrows}
\bibitem{tree-borrows}
\bibinfo{author}{Neven \surnamestart Villani\surnameend},
  \bibinfo{author}{Johannes \surnamestart Hostert\surnameend},
  \bibinfo{author}{Derek \surnamestart Dreyer\surnameend} \&
  \bibinfo{author}{Ralf \surnamestart Jung\surnameend} (\bibinfo{year}{2025}):
  \emph{\bibinfo{title}{Tree Borrows}}.
\newblock {\slshape \bibinfo{journal}{Proceedings of the ACM on Programming
  Languages}} \bibinfo{volume}{9}(\bibinfo{number}{PLDI}),
  \doi{10.1145/3735592}.

\bibitemdeclare{inproceedings}{krust}
\bibitem{krust}
\bibinfo{author}{Feng \surnamestart Wang\surnameend},
  \bibinfo{author}{Fu~\surnamestart Song\surnameend}, \bibinfo{author}{Min
  \surnamestart Zhang\surnameend}, \bibinfo{author}{Xiaoran \surnamestart
  Zhu\surnameend} \& \bibinfo{author}{Jun \surnamestart Zhang\surnameend}
  (\bibinfo{year}{2018}): \emph{\bibinfo{title}{{KRust}: A Formal Executable
  Semantics of {Rust}}}.
\newblock In: {\slshape \bibinfo{booktitle}{Theoretical Aspects of Software
  Engineering (TASE 2018)}}, \bibinfo{publisher}{IEEE}, pp.
  \bibinfo{pages}{44--51}, \doi{10.1109/TASE.2018.00014}.

\bibitemdeclare{misc}{oxide}
\bibitem{oxide}
\bibinfo{author}{Aaron \surnamestart Weiss\surnameend}, \bibinfo{author}{Olek
  \surnamestart Gierczak\surnameend}, \bibinfo{author}{Daniel \surnamestart
  Patterson\surnameend}, \bibinfo{author}{Amal \surnamestart Ahmed\surnameend}
  \& \bibinfo{author}{Nicholas~D. \surnamestart Matsakis\surnameend}
  (\bibinfo{year}{2019}): \emph{\bibinfo{title}{Oxide: A Formal Foundation for
  {Rust}'s Borrow Checker}}.
\newblock \bibinfo{note}{ArXiv:1903.00982}.

\bibitemdeclare{inproceedings}{hacl}
\bibitem{hacl}
\bibinfo{author}{Jean-Karim \surnamestart Zinzindohou{\'e}\surnameend},
  \bibinfo{author}{Karthikeyan \surnamestart Bhargavan\surnameend},
  \bibinfo{author}{Jonathan \surnamestart Protzenko\surnameend} \&
  \bibinfo{author}{Benjamin \surnamestart Beurdouche\surnameend}
  (\bibinfo{year}{2017}): \emph{\bibinfo{title}{{HACL*}: A Verified Modern
  Cryptographic Library}}.
\newblock In: {\slshape \bibinfo{booktitle}{ACM Conference on Computer and
  Communications Security (CCS)}}, \doi{10.1145/3133956.3134043}.

\end{thebibliography}

\appendix
\section{Artifact: Reproducing the Results}
\label{app:artifact}

The artifact is a Linux (amd64) container image with the proof path of
\figref{fig:pipeline} built and pinned: \aeneas{} with the ACL2
backend, the \charon{} fork with the monomorphization carve-out
(\secref{sec:backend-charon}), their Rust and OCaml toolchains, and
ACL2 with Kestrel's certified community books.  It is built by
continuous integration from the repository of~\cite{devenv}, which
also provides scripts for using the image without Docker; the v1.0.0
release is archived on Zenodo, DOI
\href{https://doi.org/10.5281/zenodo.22365956}{\code{10.5281/zenodo.22365956}}.
The image records its own provenance in
\code{/etc/aeneas-dev-manifest}:

\begin{quote}\footnotesize\begin{alltt}
aeneas = 23cf8c88b7a13ee26b3c6bea772d494b98ef64ce  (bendyarm/aeneas, acl2-backend)
charon = 58b7d543566f212cd2dabd723b06ccc23ea34075  (bendyarm/charon: upstream pin
                                                    340b1af4 + the carve-out)
acl2   = 0612757bb56f5491f2f4bab76da18fdab4ec93b6  (4,492 certified books; SBCL 2.6.1)
rustc  = nightly-2026-06-01    ocaml = 5.3.0
image  = ghcr.io/bendyarm/aeneas-acl2-dev:aeneas-23cf8c8_charon-58b7d54_acl2-0612757
digest = sha256:1931376654f7d49ce6c52bc1914ce3ea9e606491a46f1cfca65d2dff049389ae
\end{alltt}\end{quote}

\noindent
The verification subject and all books live in the \aeneas{}
repository.  \code{tests/acl2} holds the 19 generated books (one per
test crate; \code{aes\_fixslice\_encrypt.lisp} is the whole cipher,
both directions, and the rest are extraction probes and two TEA
examples), the 489-line handwritten runtime
\code{rust-primitives} (\secref{sec:backend-primitives}), and 58
handwritten proof books, 42 of which are the AES stack of
\secref{sec:proofs}, topped by \code{encrypt-correct} and
\code{decrypt-correct}.  The vendored subject and its pristine
upstream reference sit in \code{tests/src}, with the audit ledger
(\code{PORTING-\allowbreak NOTES-\allowbreak ACL2.md}, at the
repository root) and the classes of differences
documented as in \secref{sec:casestudy-audit}.

\paragraph{Reproducing.}
With Docker, \code{docker run -it} on the image above.  Without
Docker (as root on Linux amd64), the repository's
\code{scripts/bootstrap-sandbox.sh} pulls and unpacks the image over
plain HTTPS and \code{scripts/in-dev.sh} enters it.  Inside, the
shell starts in \code{/work/aeneas}:

\begin{bcode}
grep -l 'GENERATED BY AENEAS' tests/acl2/*.lisp | xargs rm
make -C tests/acl2 regen \textbackslash
  CHARON=/work/charon/bin/charon AENEAS=/work/aeneas/bin/aeneas
git status --short tests/acl2
make -C tests/acl2 verify JOBS=1
\end{bcode}

\noindent
Expected results: the \code{rm} deletes the 19 generated books, and
\code{regen} re-runs \charon{} and \aeneas{} on all 19 crates,
rewriting them; \code{git status} then prints nothing, which shows
both that every book was actually regenerated and that each is
byte-identical to the committed one.  (Deleting first matters: the
Makefile tolerates extraction failures so that the expected-failure
probe crates can run, so with the books left in place a failure could
leave a stale book and a clean status.)  Then \code{verify} certifies
all 78 books, leaving
a \code{.cert} beside every \code{.lisp}, including
\code{aes\_fixslice\_final.cert} and
\code{aes\_fixslice\_decfinal.cert}.  (\aeneas{} prints a few
\code{[Error]} diagnostics during \code{regen}, from probe crates
that deliberately exercise constructs the backend does not translate;
they are expected and do not affect the generated books.)

\paragraph{Cost.}
Measured on a 2-core, 7\,GB machine without Docker (2026-09-05):
fetching and unpacking the image, about five minutes and about
10\,GB of disk; \code{regen}, about 2\(\frac{1}{2}\) minutes;
\code{verify}, about 16 minutes wall clock.  Certification is
memory-bound: the GL bit-blasting books need several gigabytes each,
so \code{JOBS=1} is required on machines with less than about
12\,GB of RAM (with more parallelism the affected book is killed
silently); with two parallel jobs and more memory the suite takes
about twelve minutes (\secref{sec:proofs-suite}).

\paragraph{What is and is not checked.}
\code{regen} checks that the pinned toolchain reproduces the
committed books from the Rust sources; \code{verify} checks that ACL2
accepts every definition and proof.  The theorems are about the ACL2
functions the translation produces: the correspondence to the Rust
source rests on \charon{}, \aeneas{}, and our backend printer, which
are not themselves verified, and is tested by the known-answer books
(\secref{sec:proofs-suite}).  On the ACL2 side the trusted base is 
the ACL2 core plus the specifications:
the community books' AES-128 specification (\code{kestrel/crypto/aes},
validated by its
own FIPS-197 test book and by prior verifications) and the handwritten
\code{rust-primitives} model of Rust's integers, arrays, slices, and
result monad.  Each verification against the specification is also
evidence for it: independently written implementations can agree
with a wrong specification only by being wrong in the same way, and
this paper adds a third, after the JVM and x86 verifications.  The
lemma libraries the proofs use
(\code{kestrel/bv} and \code{kestrel/bv-arrays}, \code{centaur/gl}
and \code{centaur/fty}, \code{std}, \code{arithmetic-5} and
relatives) are themselves proved, adding nothing to that trusted
base: across the two main theorems' full \code{include-book} closure
(338 books), there are no \code{defaxiom}s and no trust tags.  The theorems are functional correctness
only: nothing is claimed about timing or the compiled binary.  The
\mir{}-interpreter artifact is separate from this image: its committed
sample, tests, and generation recipe live with the ACL2 books at the
commit pinned in the conclusion
(see \code{books/kestrel/rust/samples/README.md}).

\end{document}